\documentclass[aps,twocolumn,superscriptaddress,prl,noeprint]{revtex4-2}

\usepackage{pifont} 
\usepackage{bigdelim}

\usepackage{graphicx}
\usepackage{dcolumn}
\usepackage{bm}
\usepackage{natbib}

\usepackage{booktabs}
\usepackage{cancel}
\usepackage{colortbl}
\usepackage{csquotes}
\usepackage{helvet}
\usepackage{mathpazo}
\usepackage{multirow}
\usepackage{listings}
\usepackage{pgfplots}
\usepackage{xspace}
\usepackage{miller}
\usepackage[version=4]{mhchem}
\usepackage{pdfcomment}
\hypersetup{unicode}
\usepackage{siunitx}
\usepackage{tabularray}
\UseTblrLibrary{siunitx}
\usepackage{mathrsfs}
\usepackage{braket}

\usepackage{xr-hyper}
\usepackage{cleveref}
\usepackage[version=4]{mhchem}

\pgfplotsset{compat=1.14}

\newcommand{\nvminus}{\ce{NV^-}\xspace}

\newcommand{\vneutral}{\ce{V^0}\xspace}
\newcommand{\vminus}{\ce{V^-}\xspace}

\newcommand{\sivminus}{\ce{SiV^-}\xspace}
\newcommand{\sivneutral}{\ce{SiV^0}\xspace}

\newcommand{\bsneutral}{\ce{B_s^0}\xspace}

\newcommand{\nsneutral}{\ensuremath{\mathrm{N_s^0}}\xspace}

\newcommand{\ctwel}{\ce{^{12}C}\xspace}
\newcommand{\cthir}{\ce{^{13}C}\xspace}

\newcommand{\VAII}{\ce{^5A_2}\xspace}
\newcommand{\IVAII}{\ce{^4A_2}\xspace}

\mathchardef\mhyphen="2D

\DeclareSIUnit\gauss{G}
\DeclareSIUnit\ppb{ppb}
\DeclareSIUnit\ppm{ppm}

\newcommand{\sop}[2]{\ensuremath{\hat{S}_{#1}^{#2}}}

\begin{document}


\title{An optically pumped spin hexadecapole in diamond}

\author{S. J. Smith}
\affiliation{Department of Physics, University of Warwick, Coventry CV4 7AL, UK}
\author{B. G. Breeze}
\affiliation{Spectroscopy Research Technology Platform, University of Warwick, Coventry CV4 7AL, UK}
\author{J. Zhao}
\affiliation{Department of Physics, University of Warwick, Coventry CV4 7AL, UK}
\author{S. Onoda}
\affiliation{National Institutes for Quantum Science \& Technology, Takasaki Institute for Advanced Quantum Science, 1233 Watanuki, Takasaki, Gunma 370-1292 Japan}
\author{M. L. Markham}
\affiliation{Element Six Ltd., Global Innovation Centre, Fermi Avenue, Harwell OX11 0QR, UK}
\author{T. Ohshima}
\affiliation{National Institutes for Quantum Science \& Technology, Takasaki Institute for Advanced Quantum Science, 1233 Watanuki, Takasaki, Gunma 370-1292 Japan}
\author{M. E. Newton}
\affiliation{Department of Physics, University of Warwick, Coventry CV4 7AL, UK}
\author{B. L. Green}
\email{Corresponding author: b.green@warwick.ac.uk}
\affiliation{Department of Physics, University of Warwick, Coventry CV4 7AL, UK}
\affiliation{Spectroscopy Research Technology Platform, University of Warwick, Coventry CV4 7AL, UK}
\date{\today}

\begin{abstract}
Optical pumping of solid-state spins typically produces polarization (rank 1) or alignment (rank 2) referenced to the defect's principal symmetry axis. For a spin $S = 2$ in full cubic symmetry both are forbidden, leaving the rank-4 hexadecapole as the only spin alignment optical pumping can create. We observe this hexadecapolar alignment in the \VAII state of the neutral vacancy in diamond. Its EPR intensity follows the cubic harmonic $K_4$, vanishing at \qty{31.7}{\degree} from \hkl<100> in a \hkl(001) plane; its Rabi nutation contains only components which oscillate at $2\omega_1$ and $4\omega_1$, where $\omega_1$ is the nutation frequency of a thermally-polarized spin.  We observe an increase in spin echo intensity as the $a=\qty{16}{kHz}$ cubic zero-field splitting converts the hexadecapole into observable rank-1 magnetization. The spin alignment is ascribed to preferential population of the $T_2$ zero-field sublevels. \end{abstract}


\maketitle

Optically-pumped spins in solids underpin advances in quantum networking and quantum sensing \cite{Wolfowicz2021,Awschalom2018,Atature2018}. This optical pumping can either be via resonant $\Lambda$ schemes (as in the negatively-charged silicon-vacancy defect (\sivminus) in diamond \cite{Bhaskar2020}); or via non-resonant schemes, which rely on the internal details of the center itself. For instance, in the negatively-charged nitrogen-vacancy center (\nvminus, $S=1$) and neutral silicon-vacancy center (\sivneutral, $S=1$), intersystem crossing (ISC) creates quadrupolar (rank-2) spin alignment into the $m_S=0$ state, as referenced to the defect's principal symmetry axis \cite{Doherty2013, Green2017c,Rose2018}. Similarly, axial rank-2 spin alignment has been produced in SiC \cite{Soltamov2012,Widmann2015,Riedel2012}, hexagonal boron nitride \cite{Gottscholl}, and molecular spins \cite{Bayliss2020}.

A defect with full tetrahedral ($T_d$) symmetry has no anisotropy along which to align an axis. Spin-dependent processes at zero-field are invariant under time reversal, so they generate only even-rank population tensors, and $T_d$ contains no rank-2 invariant. For $S=2$, whose populations span ranks 0 to 4, the only non-trivial alignment that optical pumping can create is therefore the rank-4 cubic invariant: a spin hexadecapole which is referenced to the cube axes of the crystal itself.

Hexadecapolar (rank-4) interactions have only recently been observed in single-nucleus nuclear magnetic resonance (NMR) \cite{Travesedo2026}, while hexadecapolar moments have been constructed in atomic vapors \cite{Yashchuk2003,Acosta2008,Chai2024}, where they require multiphoton excitation because single photons carry at most rank 2 \cite{Acosta2008,Budker2002}. In solid-state defects, spin multipoles up to rank 3 have been excited and coherently controlled by microwave driving, as in the $S=3/2$ silicon vacancy in SiC \cite{Soltamov2019}, starting from an optically-pumped rank-2 spin alignment. For a cubic defect, high-rank interactions are induced by the crystal field and as we show here, optical pumping alone can produce rank-4 spin alignment. Previous studies of the neutral vacancy (\vneutral) of diamond identified a photoexcited \VAII, $S=2$ spin quintet with $T_d$ symmetry \cite{VanWyk1995}: the defect was shown to possess a highly anisotropic spin polarization behavior. In this Letter, we use electron paramagnetic resonance (EPR) to show that the photogenerated population is hexadecapolar in nature, and that it produces spin dynamics which are distinct from any lower-rank spin alignment. 

\section{A spin hexadecapole in a cubic quintet}
\begin{figure}[t]
    \centering
    \includegraphics[width=\linewidth]{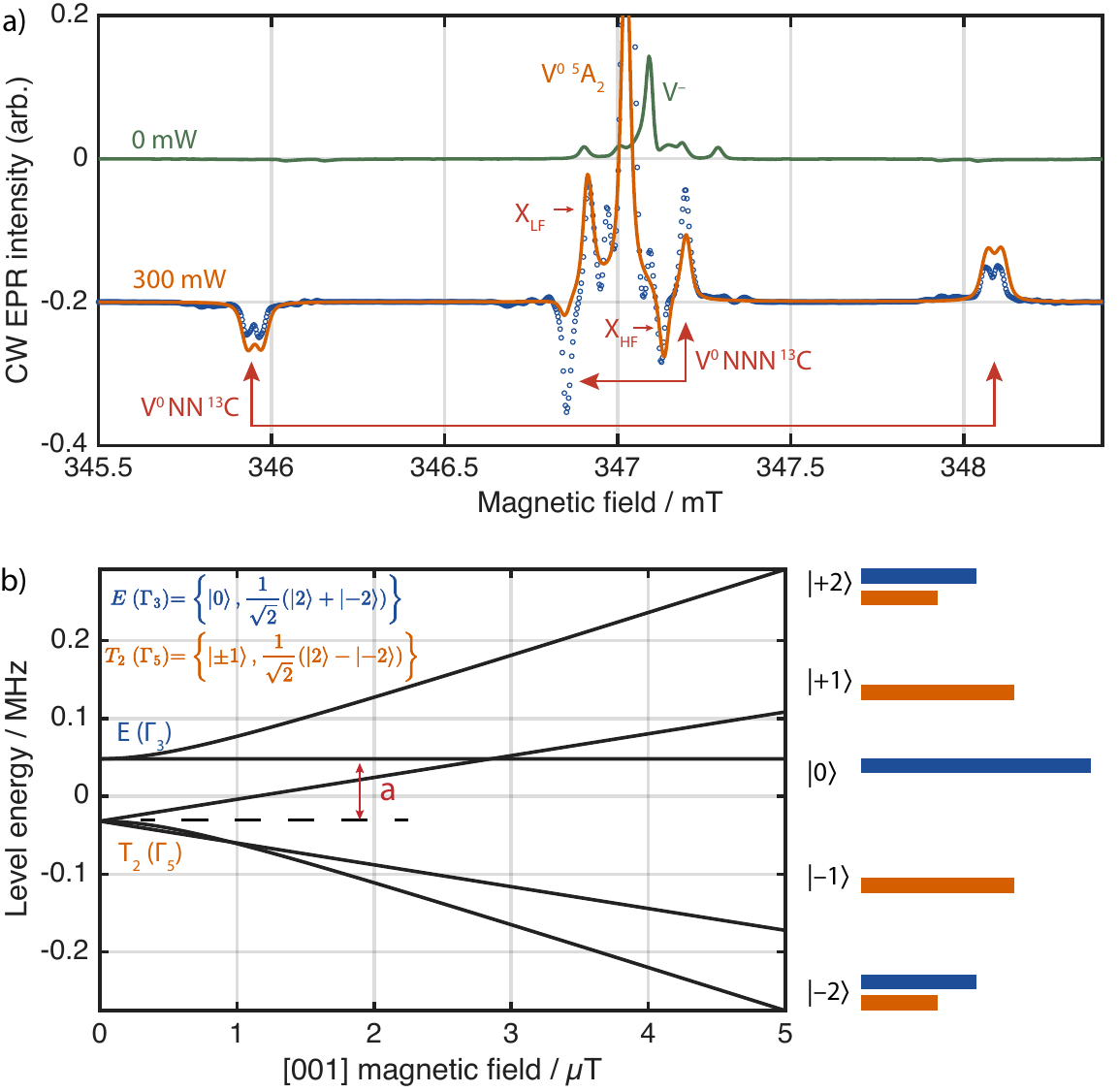}
    \caption{a) Rapid-passage EPR spectra collected with and without illumination at \qty{405}{\nano\meter}, at a sample temperature of \qty{25}{\kelvin} and $B_0\|\hkl<100>$: experimental data (green, blue) is overlaid with a simulation of the \VAII state (orange, \S\ref{subsec:S_spin_system_simulations}). The nearest-neighbor and next-nearest-neighbor \cthir hyperfine transitions are labeled: we identify the two transitions labeled $X$ as an additional set of hyperfines belonging to the \VAII (see SM for details and simulation). b) Energy level scheme of the \VAII spin system. At zero magnetic field the states form double- and triply-degenerate levels split by $|a|$ (exaggerated for clarity). The Zeeman $m_S$ populations are given in the high-field limit for a magnetic field along \hkl<100>, for the extreme cases of symmetry-driven populations entirely into the $E$ (blue) or $T_2$ (orange) manifolds.}
    \label{fig:spectra_and_energy_levels}
\end{figure}

The Hamiltonian for the \VAII state is given by 
\begin{equation}
\begin{split}
   \mathscr{H}&=g\mu_B\,\mathbf{B}\cdot\hat{\mathbf{S}} + \frac{a}{6}\Bigl[\sop{x}{4} + \sop{y}{4} +\sop{z}{4}\\
   &\quad - \frac{1}{5}S(S+1)(3S^2+3S-1)\Bigr],
   \label{eqn:hamiltonian}
\end{split}
\end{equation}
where $x,y,z$ are along the cube axes and the terms correspond to the Zeeman interaction, and the fourth-order cubic zero-field splitting, respectively \cite{Abragam1986}. At zero magnetic field, the tetrahedral crystal field splits the quintet into  a doubly-degenerate $E$ ($\Gamma_3$) and a triply-degenerate $T_2$ ($\Gamma_5$) state, split by the fourth-order cubic term $a$ [Fig.~\ref{fig:spectra_and_energy_levels}b)] \cite{Dresselhaus2008,Abragam1986}.

The details of the spin-selective photoexcited transition into the \VAII are presently unclear. However, a mechanism which provides a symmetry-driven imbalance in the feeding rates (or depopulation rates) of the $E$ and $T_2$ states will result in a net excess of population which is entirely rank-4. Crucially, the symmetry-driven feed imbalance is referenced to the crystal frame; however, the high-field EPR spectrum will depend on the projection of $E$ and $T_2$ onto the Zeeman eigenstates, and therefore the observed intensities depend on the field direction. In the following analysis, we assume that the symmetry-driven feed process produces an excess of population in the $T_2$ state; see Supplemental Material (SM) for evidence and discussion on what would change if the $E$ state were in excess.

In our high-purity, electron irradiated sample (\S\ref{sec:S_sample_details}), the major spin system present near center-field ($g\approx g_e$) is the \IVAII state of \vminus \cite{Isoya1992} [Fig.~\ref{fig:spectra_and_energy_levels}a)]. Illumination of the sample at \qty{405}{\nano\meter} photogenerates the \VAII state of \vneutral. For a \hkl<100> magnetic field, the four $\Delta m_S=\pm1$ transitions have relative intensities ($-1$, $+3$, $-3$, $+1$) [Fig.~\ref{fig:S_intensity_anisotropy}]: their total sum is zero and hence no net absorption is visible for the $\ce{^{12}C}$ transitions except in the case of non-zero $a$ (Eq.~\ref{eqn:hamiltonian}), which removes the degeneracy and produces a series of very closely-spaced transitions. 

\begin{figure}[tbhp]
    \centering
    \includegraphics[width=\linewidth]{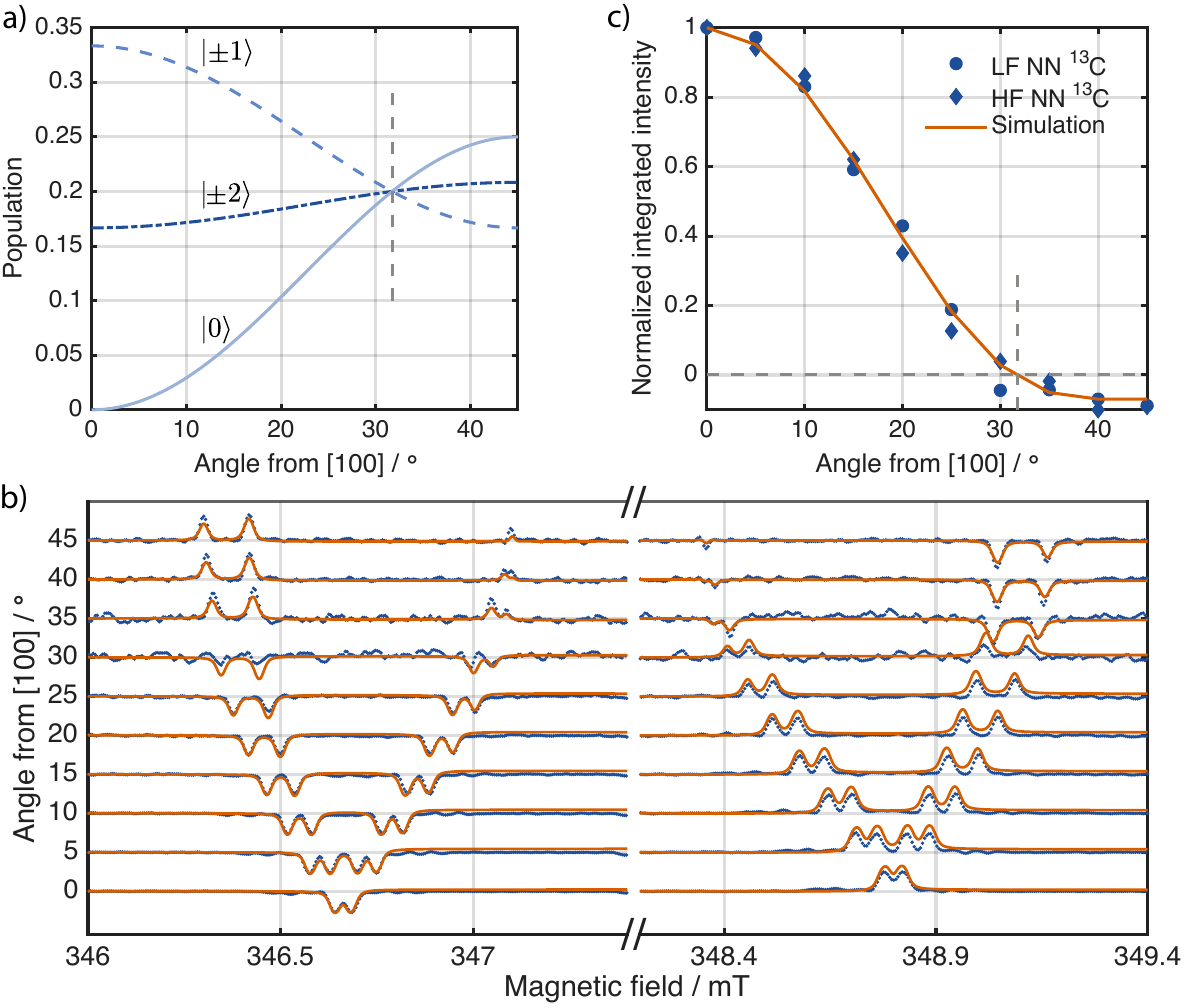}
    \caption{a) Populations of the $m_S$ Zeeman projections within the \hkl(001) plane, according to a pumping mechanism which feeds only the $T_2$ manifold. At \qty{31.7}{\degree} all populations are equal and the \VAII signal is undetectable. b) Plots of the nearest-neighbor (NN) \cthir hyperfines within the \hkl(001) plane from \hkl[100] to \hkl[110], at room temperature. Each spectrum (experimental, blue) is normalized to itself for clarity and overlaid with a simulation from the model (orange, \S\ref{subsec:S_spin_system_simulations}). Quantitative signal intensities are given in the following panel. c) Comparison of in-plane low-field (LF) and high-field (HF, inverted for clarity) NN hyperfine intensities against the simulation integrated over the same window as the data.}
    \label{fig:anisotropy_plots}
\end{figure}

The angular dependence of the non-equilibrium Zeeman-state population differences arising from selective population of the $T_2$ ($\Gamma_5$) manifold follows the fourth-order cubic harmonic, ($K_4=n_x^4+n_y^4+n_z^4-3/5$), rather than a purely axial dependence; for rotation within the \hkl(001) plane, this reduces to a characteristic fourfold angular dependence, $K_4=(3+5\cos4\theta)/20$ (\S\ref{sec:S_the_model}). This expression has nodes on a surface around each \hkl<100> (analogous to the magic angle \qty{54.7}{\degree} for a rank-2 interaction). For rotation in a \hkl(001) plane, the null occurs at $\cos4\theta=-3/5$ ($\theta\approx\qty{31.7}{\degree}$), and subsequently $K_4$ changes sign [Fig~\ref{fig:anisotropy_plots}a)]. 

Angular variation of the spectrum in a \hkl(001) plane indicates that the nearest-neighbor (NN) \ce{^{13}C} hyperfines almost entirely disappear at approximately \qty{30}{\degree} from \hkl<100>, beyond which they invert. We note that previous reports observed the same phase flip at \qty{\approx30}{\degree} from \hkl<100> in a \hkl(110) plane \cite{VanWyk1995}: our model predicts \qty{29.7}{\degree} in this case. Normalized spectral simulations using the symmetry-determined populations [Fig.~\ref{fig:anisotropy_plots}b)] show that the experimental results are qualitatively described by the hexadecapole model. Quantitative analysis of hyperfine intensities shows close agreement between model predictions and measured intensities [Fig.~\ref{fig:anisotropy_plots}c)].

\section{Rank-4 nutations}
A standard result for higher-spin systems is that the $\Delta m_S=\pm1$ transitions can be treated as a two-level (spin-1/2) subspace if they are well-separated in energy from the other transitions (i.e., other transitions are outside the pulse bandwidth) \cite{Astashkin1990}. Here, the specific nutation rate depends on the $m_S$ numbers of the states between which the transition occurs, with 
\begin{equation}
    \omega_{m_S\rightarrow m_S\pm1} = \omega_1 \sqrt{S(S+1)-m_S(m_S\pm1)}\;,
    \label{eqn:ms_nutation_frequency}
\end{equation}
where $\omega_1$ is the nutation frequency of a simple spin-1/2 system. On this basis, the transitions between lower-$|m_S|$ states always nutate at a higher frequency than the higher-$|m_S|$ states, for a given $S$. However, if the separation between the lines is much smaller than the pulse amplitude (e.g., if $\omega_1/2\pi=\SI{6}{\mega\hertz}$ and the line separation is \SI{10}{\kilo\hertz}), then the whole ensemble nutates simply at $\omega_1$ when the populations are standard thermal populations \cite{Astashkin1990,Stoll1998}.

\begin{figure}[tp]
    \centering
    \includegraphics[width=\linewidth]{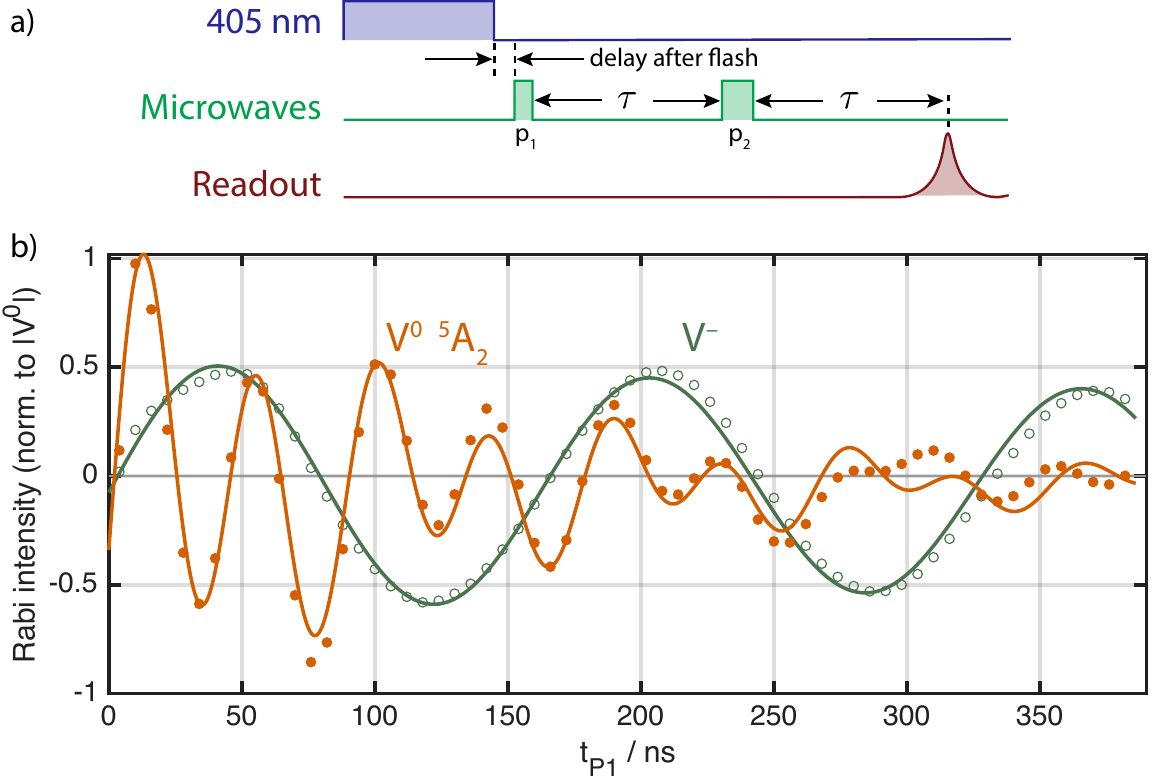}
    \caption{a) Pulse sequence used to record spin/orbital lifetimes, echo-detected nutations, and phase memory $T_m$. b) Room-temperature echo-detected nutations of \vneutral and \vminus, recorded simultaneously. The length of $p_1$ was increased, with $p_2$ and $\tau$ fixed at \num{80} and \qty{800}{\nano\second}, respectively, and a laser power of \qty{300}{\milli\watt}. The solid lines are fits to the data using the model outlined in the text.}
    \label{fig:nutations_and_pulse_sequence}
\end{figure}

A hexadecapolar spin alignment produces observable spin dynamics which are not possible for lower-rank systems. A pulse of angle $\theta_p = \omega_1 t_p$ turns the rank-4 populations into coherences. EPR uses rank-1 detection operators ($\propto\langle\sop{x}{}\rangle,\langle\sop{y}{}\rangle$): the detectable rank-1 nutation is proportional to $(2\sin2\theta_p + 7\sin4\theta_p)$ (see SM). The nutation therefore contains only $2\omega_1$ and $4\omega_1$ components in the symmetry-fixed ratio 2:7. A thermal (rank-1) population gives a response proportional to $\sin\theta_p$ (irrespective of the thermal spin's $S$): only populations of rank-4 and above can produce a $4\omega_1$ component.

We record echo-detected nutations of \VAII and the thermally-populated \IVAII state of \vminus simultaneously by changing the length of the first pulse [Fig~\ref{fig:nutations_and_pulse_sequence}a] and using transient detection to spectrally separate the responses. The \VAII nutation is dominated by a fast $4\omega_1$ component, with a secondary $2\omega_1$ component [Fig.~\ref{fig:nutations_and_pulse_sequence}b)]. The \IVAII \vminus system nutates at $\Omega=\sqrt{\omega_1^2+\Delta^2}$ \cite{Torrey1949,Jelezko2004} --- as expected for a thermally-populated system which is detuned by $\Delta$ from the pulsed microwave frequency. 

Simultaneous fitting of both systems, using the theoretical \vneutral amplitude ratio of 7:2 for the $4\omega_1$ and $2\omega_1$ components, respectively (\S\ref{sec:S_the_model}) gives $\omega_1/2\pi=\qty{5.68}{\mega\hertz}$ and $\Delta/2\pi=\qty{1.94}{\mega\hertz}$ --- matching the \vneutral-\vminus separation observed in continuous wave spectra (\qty{\approx2.0}{\mega\hertz}). Relaxing the amplitude ratio for \VAII returns a ratio of \numrange{2.8}{3.8} at \qty{95}{\percent} confidence. 

Microwave field ($B_1$) inhomogeneity damps each nutation harmonic proportional to its frequency \cite{DeRaedt2012}. This is visible in Fig.~\ref{fig:nutations_and_pulse_sequence}b) where the $4\omega_1$ term is damped more rapidly than the lower-frequency component. Fitting both components to a common envelope decay constant ($T_R$ at $\omega_1$; $T_R/2$ at $2\omega_1$ etc) gives an extrapolated envelope of $T_{R}\approx\qty{500}{\nano\second}$ for \vneutral, compared to a measured $T_{R}\approx\qty{1600}{\nano\second}$ for \vminus. Both nutations were recorded simultaneously and hence were subject to the same $B_1$ inhomogeneity: the \VAII nutation therefore undergoes an additional damping mechanism beyond shared field inhomogeneity. 

\section{Spin dynamics}
Measurements of the \VAII intensity as a function of illumination time (at \qty{300}{\milli\watt}) indicate that the spin system is photogenerated with an exponential time constant of approximately \qty{2.5}{\milli\second} (\S\ref{sec:S_exp_details}). By increasing the delay after flash (DAF, Fig.~\ref{fig:nutations_and_pulse_sequence}a)), we measure an exponential decay of $\qty{9.2(1.5)}{\milli\second}$ at \qty{25}{\kelvin}, in agreement with the literature value of $\qty{9.0(0.8)}{\milli\second}$ at \qty{5}{\kelvin} \cite{VanWyk1995}. It is not yet clear whether this is an orbital or spin lifetime limit.

\begin{figure}[bth]
    \centering
    \includegraphics[width=\linewidth]{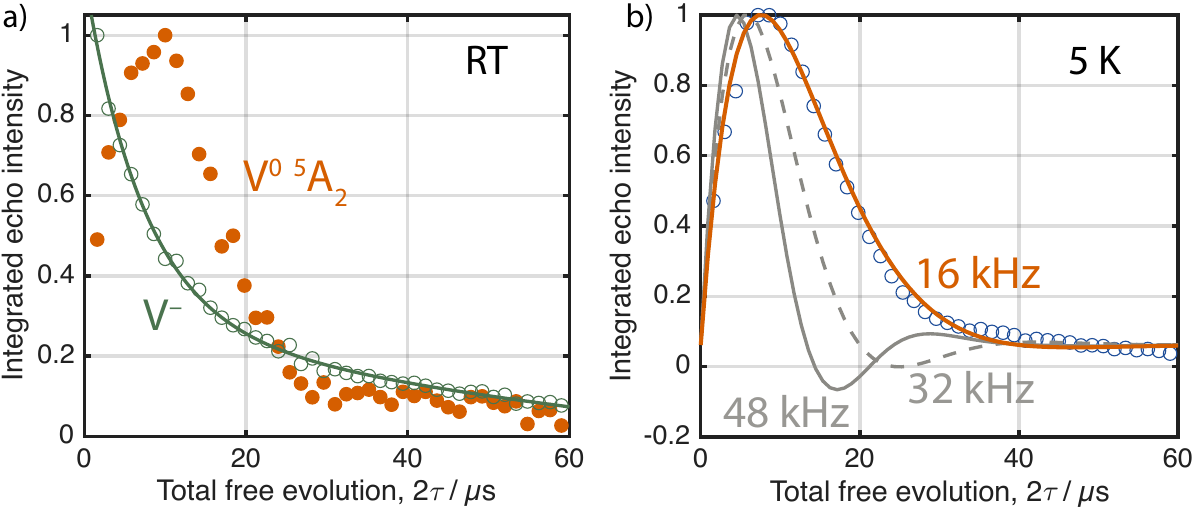}
    \caption{a) Room-temperature echo decay of the \vneutral and \vminus centers. \vminus fit with a biexponential as a guide to the eye. b) Low-temperature echo decay of \vneutral. The magnitude of $a$ causes oscillation of the rank-1 component of the decay, with higher-frequency oscillations corresponding to higher magnitudes of $a$. The echo decay measurement therefore gives a direct measurement of $|a|$ in the absence of significant strain distribution. All three have been multiplied by an exponentially-decaying envelope of $T_m=\qty{8.8}{\micro\second}$:  see text for details of parameters and model.}
    \label{fig:t2_results}
\end{figure}

Echo-decay measurements of the \vneutral \VAII exhibit an unusual rise before subsequently decaying [Fig.~\ref{fig:t2_results}], while the \vminus \IVAII (recorded in the same measurement) decays monotonically. This phenomenon is observed at both room temperature and \qty{5}{\kelvin}, and is a predicted behavior for a hexadecapolar spin alignment. The initial rank-4 photogenerated populations are invisible to the rank-1 EPR detection operators: we require the cubic zero-field splitting $a$ to convert the rank-4 coherences into rank-1 magnetization. By fitting the response to an analytical model (\ref{eqn:S_pulse_response_arbitrary_pulses}) with the measured pulse angles ($\num{24.5}$ and $\qty{49}{\degree}$ for $p_1$, $p_2$ respectively [Fig.~\ref{fig:nutations_and_pulse_sequence}a]), we extract a mean cubic zero-field parameter $|a|=\qty{16(3)}{\kilo\hertz}$ and a phase-memory time $T_m=\qty{9.0(6)}{\micro\second}$ [Fig.~\ref{fig:t2_results}b)]. The fit cannot separate $T_m$ from a spread of $|a|$ across the ensemble: both suppress the echo at long $\tau$, and fits with $T_m=\num{8}$ to \qty{25}{\micro\second} (with correspondingly broader distributions of $|a|$) produce similar results. However, the initial rise is governed by $|a|$ only and therefore provides an independent route to fixing the cubic zero-field splitting.

Thermally-populated $S=2$ echoes can produce oscillations in the echo-decay; however, our modeling indicates that this requires $|a|>\qty{50}{\kilo\hertz}$ to reproduce the approximate shape measured. Analysis of the next-nearest neighbor (NNN) \cthir hyperfines set $|a|<\qty{30}{\kilo\hertz}$ and hence we exclude a thermal origin to the rise. We note that the initial spin populations are identical in our nutation and echo decay models: a thermally-populated echo is incompatible with the observed nutation behavior.

The magnitude of the cubic zero-field splitting parameter $a$ is constrained by a combination of hyperfine analysis and our echo-decay results. To determine the sign of $a$, spectral analysis of slow-passage CW spectra sets $sgn(a\cdot A_{\text{iso},NN})>0$, where $A_{\text{iso},NN}$ is the isotropic component of the NN \cthir hyperfine interaction [Fig.~\ref{fig:S_slow_passage_a_and_T2_comparison}]. Given the high localization of unpaired electron spin density on the NN \cite{VanWyk1995}, we expect $A_{\text{iso},NN}>0$ and hence we infer $a>0$. The two transitions labeled $X_{HF}$, $X_{LF}$ in Fig.~\ref{fig:spectra_and_energy_levels}a) scale with the rest of the \VAII spectrum in all our measurements. Their opposite phase to the NN and NNN transitions is consistent with $A_\text{iso}<0$ i.e., negative spin density through spin polarization and hence we tentatively assign them as a further \cthir shell with $|A|\approx\qty{6}{\mega\hertz}$.

\section{Conclusion}
The observed hexadecapolar spin alignment is a result of symmetry alone: any spin-selective step into (or out of) the \VAII state which respects the defect's $T_d$ symmetry can only produce an imbalance in the populations of the $E$ and $T_2$ sublevels: our measurements indicate a $T_2$ excess. This alignment is locked to the crystal axes but the observed spectrum depends on the magnetic field orientation due to their projection on to the high-field Zeeman states.

Multilevel spins are attracting growing interest as qudits, including donors in silicon \cite{FernandezdeFuentes2024,Yu2025} and color centers in SiC and diamond \cite{Adambukulam2024,Hesselmeier2024}. Optically-addressable defects with $S\geq2$ are nonetheless rare and to our knowledge the \VAII is the first identified defect in which nonresonant optical pumping alone creates a rank-4 state. The tetrahedral symmetry and robust spin initialization of the high-rank \VAII state motivates future work to identify optical or electrical readout methods that would enable single-defect spectroscopy.  

In NV ($S=1$) centers, double quantum ($|q|=2$) coherences between $m_S=\pm1$ states accumulate phase at twice the single-quantum rate \cite{Fang2013,Mamin2014}. These coherences are insensitive to crystal strain and in combination with spin-bath driving have been used to extend ensemble dephasing times by over an order of magnitude \cite{Bauch2018}. The \VAII enables the next step: a single non-selective pulse can create coherence orders up to $|q|=4$, enabling four-quantum Ramsey sensing and hence $4\times$ phase accumulation compared to a standard single quantum scheme. Additionally, both $\ket{\pm2}$ states shift identically under strain and the cubic term, so the four-quantum coherence is insensitive to both to first order. A four-quantum coherence requires $S\geq2$ and so has no counterpart in the $S\leq3/2$ defects typically used for sensing.



\section{Acknowledgments}
\begin{acknowledgments}
This work was supported by funding from the Engineering and Physical Sciences Research Council (EPSRC) through the UK Quantum Biomedical Sensing (Q-BIOMED) Research Hub (EPSRC EP/Z533191/1) and the EPSRC Prosperity Partnership Project, Engineered Diamond Technologies (EPSRC EP/V056778/1).

During the preparation of this manuscript, we became aware of an independent study by Mindarava et al.\ reporting related studies on the \VAII state of the neutral vacancy in diamond \cite{Mindarava2026}. Their results focus on the room-temperature spin properties of the \VAII hexadecapole with $B\|\hkl<100>$ and its use for nuclear hyperpolarization, and are complementary to those presented here. We thank the authors for coordinating the simultaneous posting of our manuscripts.

\end{acknowledgments}

\clearpage

\renewcommand{\theequation}{S\arabic{equation}}
\renewcommand{\thefigure}{S\arabic{figure}}
\renewcommand{\thetable}{S\arabic{table}}
\renewcommand{\thesection}{S\arabic{section}}

\setcounter{figure}{0}
\setcounter{equation}{0}

\onecolumngrid

\makeatletter
\renewcommand{\c@secnumdepth}{0}
\makeatother

\begin{center}
    \Large{Supplemental Material}
\end{center}
\appendix

\section{The model}
\label{sec:S_the_model}
The \VAII system is modeled as an $S=2$ spin with isotropic $g$, with the fourth-order cubic zero field splitting term and multiple sets of \cthir hyperfines included:
\begin{align}
    \mathscr{H}&=g\mu_B\,\mathbf{B}\cdot\hat{\mathbf{S}}+\mathscr{H}_{\rm cub}+\sum_k\Bigl(\hat{\mathbf{S}}\cdot\mathbf{A}_k\cdot\hat{\mathbf{I}}_k-g_n\mu_N\,\mathbf{B}\cdot\hat{\mathbf{I}}_k\Bigr),\\
\mathscr{H}_{\rm cub}&=\frac{a}{6}\Bigl[\hat S_x^4+\hat S_y^4+\hat S_z^4-\tfrac{102}{5}\Bigr]=a\Bigl(\hat{P}_E-\tfrac25\,\mathbb 1\Bigr),
\end{align}
where $\hat{P}_E$ is the projector onto the $E$ state. 

Within a tetrahedral field, the quintet splits into a $T_2$ triplet and an $E$ doublet \cite{Dresselhaus2008,Abragam1986} at energies of $-\frac{2}{5}a$ and $\frac{3}{5}a$, respectively \cite{Abragam1986} [Fig.~\ref{fig:spectra_and_energy_levels}b)]. These states are labeled by the cube axes, not the Zeeman field --- by rotating the Zeeman field we are changing how the states are interacting with the underlying feeding symmetry, which itself remains fixed.

At zero field, quantizing along a cube axis, the states are given by (see Table 4 of \cite{Abragam1986}):
\begin{align}
    E \;(\Gamma_3) &= \left\{ \ket{0}, \frac{1}{\sqrt{2}}\left(\ket{2}+\ket{-2}\right) \right\} \label{eqn:e_spin_states}\\
    T_2 \;(\Gamma_5) &= \left\{ \ket{\pm1}, \frac{1}{\sqrt{2}}\left(\ket{2}-\ket{-2}\right) \right\}
\end{align}

\subsection{Manifold populations and spin alignment}
We interpret the photogenerated \VAII populations in terms of selective feeding or depopulation of the $E$ or $T_2$ states. Our results do not allow us to distinguish between state-selective feed rates or depopulation rates, so we assume that the observed populations arise due to state-selective population henceforth, for simplicity. 

We assume that all states within a particular manifold ($E,T_2$) are fed / depopulated equally, so the spin alignment can be written in terms of a single parameter $f$ which describes the fraction of the feed into \VAII which enters the $E$ manifold (and $1-f$ into $T_2$). For a total feed rate $G$ into \VAII, and a common orbital decay rate $k$ for all states, the steady-state populations of $E$ and $T_2$ (neglecting spin-lattice relaxation) are given by
\begin{equation}
    N_E=\frac{fG}{k},\qquad N_{T_2}=\frac{(1-f)G}{k}.
\end{equation}
The value $f=2/5$ gives no net spin alignment (all five Zeeman states within the two manifolds are fed equally). 

The corresponding density matrix of the generated state is given by
\begin{equation}
    \rho(f)=\frac{1-f}{3}\,\mathbb 1+\frac{5f-2}{6}\,\hat{P}_E,\qquad
\rho(f)-\frac{\mathbb 1}{5}=\frac{5f-2}{6}\Bigl(\hat{P}_E-\tfrac25\mathbb 1\Bigr)=\frac{5f-2}{6a}\,\mathscr{H}_{\rm cub}\;.
\label{eqn:S_density_matrix_construction}
\end{equation}
The spin alignment is therefore proportional to the rank-4 cubic term and independent of $a$ (recalling that $a$ is a scaling term in $\mathscr{H}_{\text{cub}}$). The absolute magnitude of the spin alignment (both in terms of total orbital population, and the manifold imbalance $f$) requires numerical evaluation of $G$, $k$, and a spin-counting measurement against a suitable reference to determine $N=N_E+N_{T_2}$. The only observable effect of a net population excess in $E$ or $T_2$ is a phase factor of $-3/2$ in all measurements (i.e., absorption transitions flip to emission, and vice-versa). Our simulations are all performed with $f=0$ --- see \S\ref{subsec:S_a_E_T2_populations} for reasoning. 

\subsection{Population anisotropy}
Decomposition of the density matrix $\rho(f)$ into spherical tensors shows that it contains only rank-0 and rank-4 components irrespective of the value of $f$, except when $f=2/5$ where $\rho$ is purely rank-0. As per (\ref{eqn:S_density_matrix_construction}), the high-field Zeeman populations are given by $1/5$ plus a rank-4 term which is scaled by $5f-2$. Observable EPR transitions arise only due to differences in populations between states, and hence the expected anisotropy relates only to the rank-4 component.

\begin{figure}[t]
    \centering
    \includegraphics[width=0.5\linewidth]{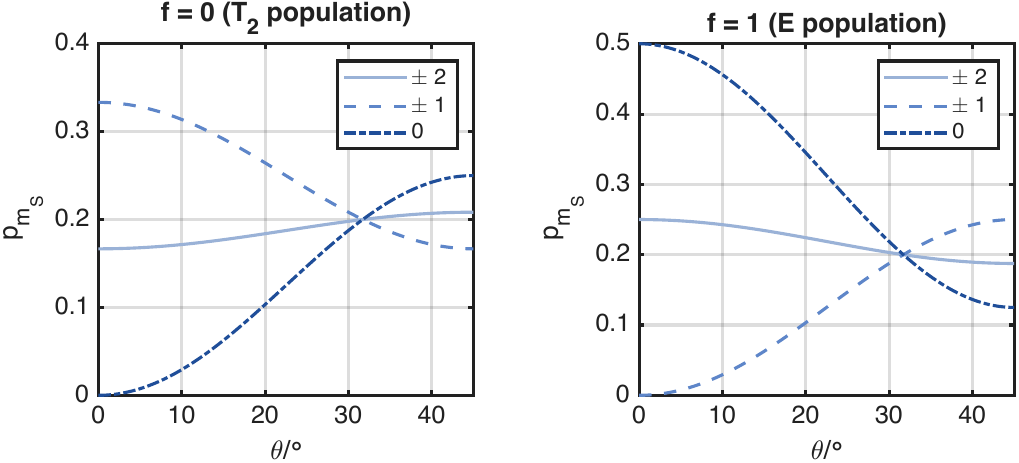}
    \caption{Populations of $m_S$ states as a function of in-plane angle $\theta$ for population wholly into (left) $T_2$ and $E$.}
    \label{fig:S_population_anisotropy}
\end{figure}

We define the fourth-order cubic harmonic
\begin{align}
    K_4(n_x,n_y,n_z) &= n_x^4+n_y^4+n_z^4 - \frac{3}{5},
\end{align}
where $I_4=n_x^4+n_y^4+n_z^4$ is the fourth-order cubic invariant. For a magnetic field rotating in the \hkl(001) plane from \hkl[100] towards \hkl[010], $\mathbf{B}=(\cos\theta,\sin\theta,0)$, and 
\begin{equation}
    K_4(\theta)=\cos^4\theta+\sin^4\theta-\frac{3}{5}=\frac{3+5\cos4\theta}{20}.
\end{equation}
The populations of the (\ce{^{12}C}) Zeeman states at an angle $\theta$ are then given by 
\begin{align}
    p_{\pm2}(\theta)&=\frac{1}{5}+\frac{5f-2}{24}K_4(\theta)\\
    p_{\pm1}(\theta)&=\frac{1}{5}-\frac{5f-2}{6}K_4(\theta)\\
    p_{0}(\theta)&=\frac{1}{5}+\frac{5f-2}{4}K_4(\theta)
\end{align}
These populations are plotted in Fig.~\ref{fig:S_population_anisotropy}). At $\cos4\theta=-3/5$ ($\theta\approx\qty{31.7}{\degree}$), all populations are equal. Each individual transition changes sign at this angle. The \ctwel line scales as $(5f - 2)aK_4^2(\theta)$ and therefore vanishes and returns without inversion; the \cthir hyperfine groups scale as $K_4(\theta)$ and invert.

\subsection{Transition intensities}
In our measurements, the \VAII populations are dominated by the rank-4 spin alignment rather than thermal populations, and therefore we consider only the rank-4 component here.

The four $\Delta m_S=\pm1$ transitions of a rank-4 population sum to zero (and the rank-0 component does not yield any population difference and hence any EPR transition). If $a=0$, then all \ce{^{12}C} transitions are degenerate and the optically-pumped \ce{^{12}C} system would be entirely EPR-silent. Coupling to \cthir neighbors introduces energy shifts which lifts the degeneracy of hyperfine transitions even in the absence of $a$: this effect is the reason that the hyperfine transitions are relatively more intense than the \qty{1.1}{\percent} \cthir abundance would suggest.

\begin{figure}[t]
    \centering
    \includegraphics[width=0.5\linewidth]{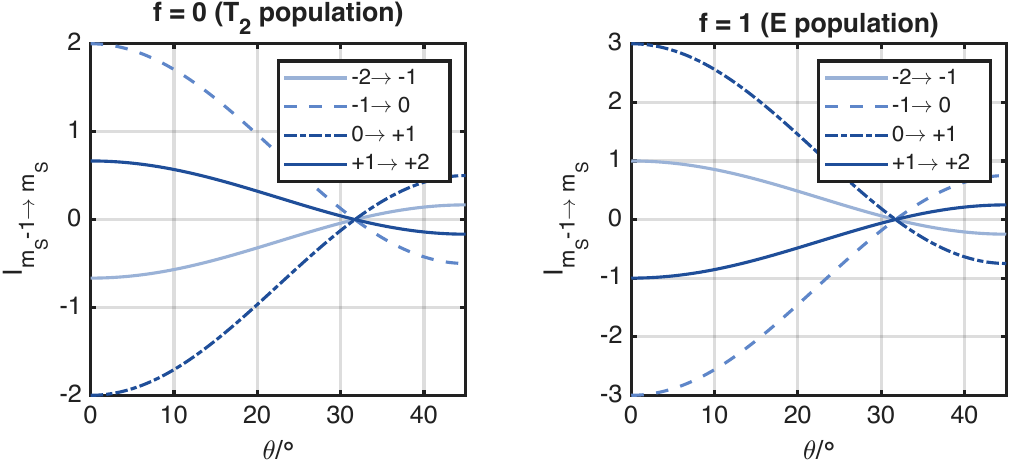}
    \caption{Intensities of the \ce{^{12}C} transitions as a function of in-plane angle $\theta$ for population wholly into (left) $T_2$ and $E$. For these two extrema, the difference is a factor of $-3/2$ for the population of identical states.}
    \label{fig:S_intensity_anisotropy}
\end{figure}

For the \ce{^{12}C} transitions, the intensity of the single-quantum transitions are given by [Fig.~\ref{fig:S_intensity_anisotropy}]
\begin{equation}
    I_{m_S-1\rightarrow m_S}(\theta)\propto|\braket{m_S|\sop{S}{+}{}|m_S-1}|^2(p_{m_S-1}(\theta)-p_{m_S}(\theta))\propto\frac{5(5 f-2)}{6}K_4(\theta)(1,-3,3,-1).
\end{equation}

\subsection{Microwave pulse response}
\label{subsec:S_nutation_rates}
In the high-field secular approximation, we assume that the \VAII has an initial photogenerated state
\begin{equation}
    \rho(\theta,f)=\frac{\mathbb 1}{5}+\frac{5(5f-2)}{1440}\,K_4(\theta)\,\hat O_4^0,\qquad
\hat O_4^0=\bigl(35\hat S_z^4-155\hat S_z^2+72\bigr) = 12 \,\mathrm{diag}(1,-4,6,-4,1)
\end{equation}
where $\hat{O}_4^0$ is the fourth-order axial Stevens operator. A rotation through $\theta_p=\omega_1t_p$ ($\hat{U}_p(\theta_p)=e^{-i\theta_p\sop{x}{}}$) produces a state 
\begin{equation}
    \rho^\prime(\theta,\theta_p,f)=\hat{U}_p(\theta_p)\rho(\theta,f)\hat{U}_p^\dagger(\theta_p).
\end{equation}
Assuming ideal hard pulses, it is a standard result that if all transitions of a given thermally-populated spin system are within the pulse bandwidth, then the system will nutate at the spin-1/2 frequency $\omega_1$ \cite{Astashkin1990,Stoll1998}. The \VAII is distinct from a thermally-populated system excited with all transitions within the pulse bandwidth, as a result of the rank-4 population differences. As rotation preserves rank, and the initial state contains no rank-1 component required for standard EPR detection operators ($\braket{\sop{x}{}},\braket{\sop{y}{}}$), we expect no immediate signal on the \ce{^{12}C} transitions.

All pulsed experiments reported in this manuscript are detected using a Hahn echo sequence ($\text{p}_1-\tau-\text{p}_2-\tau-\text{detect}$) [Fig.~\ref{fig:nutations_and_pulse_sequence}a)]. We neglect the cubic interaction $\mathscr{H}_\text{cub}$ during the pulses (since $|a|\ll|\omega_1|$), but must consider its effect during each free evolution. For the nutation experiments, the length of pulse 1 ($t_{p_1}$) was changed, while keeping the second pulse length constant. For a Hahn echo sequence with refocusing pulse $\hat{U}_{\pi_y}$, the cubic interaction accumulates over both free evolution ($\tau$) periods, as $\hat{O}_4^0$ is invariant under a $\qty{180}{\degree}$ rotation about $x$ or $y$. As a result, the effective free-evolution propagator is 
\begin{equation}
    \hat{U}_\text{free}(\theta,\tau)=e^{-i\frac{\pi\tau a}{12}K_4(\theta)\hat{O}_4^0},
\end{equation}
where $a$ is the zero-field splitting between the $E$ and $T_2$ manifolds.

The phase-sensitive echo amplitude is detected via the transverse magnetization,
\begin{equation}
    V(\theta,\theta_{p_1},\tau,f)=\text{Tr}\left(\sop{+}{}\rho_\text{echo}\right)=-\frac{5(5f-2)}{1440}K_4(\theta)\text{Tr}\left(\sop{-}{}\hat{U}_\text{free}(\theta,\tau)\hat{U}_{p_1}(\theta_{p_1})\hat{O}_4^0\hat{U}_{p_1}^\dagger(\theta_{p_1})\hat{U}_\text{free}^\dagger(\theta,\tau)\right).
\end{equation}
Using the standard $S=2$ expressions for the spin operators, 
\begin{equation}
    V(\theta,\theta_{p_1},\tau,f)=\frac{5(2-5f)}{192}\,K_4(\theta)\Bigl[\sin\bigl(5\pi K_4(\theta)\,a\tau\bigr)+3\sin\bigl(10\pi K_4(\theta)\,a\tau\bigr)\Bigr]\bigl(2\sin(2\theta_{p_1})+7\sin(4\theta_{p_1})\bigr)
    \label{eqn:S_pulse_response_perfect_pi}
\end{equation}
The $\theta_{p_1}$ dependence follows because a rotation cannot change the rank of the state. The first pulse converts the initial axial rank-4 alignment into rank-4 coherences of order $q=0,\pm1,\dots,\pm4$ (between states differing by $\Delta m_S=q$), with weights given by the Wigner functions $d^4_{q,0}(\theta_{p_1})$. Only the single-quantum part ($q=\pm1$) is converted into an echo by $\mathscr{H}_\text{cub}$ during the free evolution, so the echo is proportional to $d^4_{1,0}(\theta_{p_1}) = -\left(\frac{\sqrt{5}}{32}\right)\Bigl(2 \sin (2\theta_{p_1}) + 7 \sin (4\theta_{p_1})\Bigr)$. This fixes the 7:2 ratio of the $4\omega_1$ and $2\omega_1$ components independently of $\tau,a,f,\theta$, and the refocusing-pulse angle (see (\ref{eqn:S_pulse_response_arbitrary_pulses})). $d^4_{1,0}$ vanishes at $\theta_{p_1} = \pi/2$, so a conventional $\pi/2$ first pulse gives no echo; its magnitude is largest near $\theta_{p_1} \approx \qty{24}{\degree}$ and \qty{69}{\degree}.

In Fig.~\ref{fig:nutations_and_pulse_sequence}b), the experimental traces of \vneutral and \vminus are fit simultaneously. The functional form of the fits is:
\begin{align}
    \vneutral &:\quad A_{0}\left(7\sin(4\omega_1 t_{p_1}+\phi_0)e^{-4 t_{p_1}/T_{R,0}}+2\sin(2\omega_1 t_{p_1}+\phi_0)e^{-2 t_{p_1}/T_{R,0}}\right)+c_0\\
    \vminus &: \quad A_{-}\sin(\Omega t_{p_1}+\phi_-)e^{- t_{p_1}/T_{R,-}}+c_-; \; \Omega=\sqrt{\omega_1^2+\Delta^2}\;.
\end{align}
A single value of $\omega_1$ was fit to both traces simultaneously. The detuning $\Delta$ from the resonant microwave frequency was left as a free parameter and compared to the CW spectra post-fitting: the fitted $\Delta=\qty{1.94}{\mega\hertz}$ is consistent with the $\qty{\approx2}{\mega\hertz}$ separation of the principal peaks of \vneutral and \vminus. $c_0$ and $c_-$ are simply offsets here. Full 16-step phase cycling was employed in all experiments to eliminate spurious echoes and detector offsets, and also to select the Hahn-echo coherence-transfer pathway $q=0\rightarrow +1\rightarrow -1$.

\subsection{Echo decay experiments}
The expression (\ref{eqn:S_pulse_response_perfect_pi}) is correct for a perfect refocusing pulse $\hat{U}_{\pi_y}$. For the more general case where the second pulse isn't a perfect $\pi$ pulse, the appropriate expression is 
\begin{equation}
    V(\theta,\theta_{p_1},\theta_{p_2},\tau,f)=\frac{5(2-5f)}{192}\,K_4(\theta)\,\bigl(2\sin\left(2\theta_{p_1}\right)+7\sin\left(4\theta_{p_1}\right)\bigr)\,g(\chi,\theta_{p_2}),\qquad \chi(\theta,\tau)=5\pi K_4(\theta)\,a\tau
    \label{eqn:S_pulse_response_arbitrary_pulses}
\end{equation}
where
\begin{equation}
\begin{split}
g(\chi,\theta_{p_2})&=\tfrac14\sin^2\left(\tfrac{\theta_{p_2}}{2}\right)\Bigl[6(1+2c)(1-3c^2)\sin\left(2\chi\right)+9(1+c)^2(1-2c)\\&\sin\left(\tfrac{3\chi}{2}\right)-(1-c)^2(1+2c)\sin\left(\chi\right)-6c(1-c^2)\sin\left(\tfrac{\chi}{2}\right)\Bigr],\qquad c=\cos\theta_{p_2}.    
\end{split}
\end{equation}
For the low-temperature echo-decay measurements, $\omega_1/2\pi=\qty{3.1}{\mega\hertz}$: the employed pulse lengths of $t_{p_1}=\qty{22}{\nano\second}$ and $t_{p_2}=\qty{44}{\nano\second}$ correspond to approximate rotations $\theta_{p_1}=\qty{24.5}{\degree}$ and $\theta_{p_2}=\qty{49}{\degree}$. The analytical fits given in Fig.~\ref{fig:t2_results} are generated by (\ref{eqn:S_pulse_response_arbitrary_pulses}) multiplied by a phenomenological envelope $Ae^{-2\tau/T_m}$.

\section{Experimental details}
\label{sec:S_exp_details}
All EPR measurements were collected using a Bruker E580 EPR spectrometer at X-band. The instrument was used in both pulsed and continuous wave (CW) modes. The sample was mounted into a Bruker ER 4118X-MD5 resonator, which was itself housed inside an Oxford Instruments CF935 cryostat (including for room temperature measurements). 

``Rapid passage'' measurements were collected in the pseudo-rapid passage regime described in \cite{Cann2009}. This is distinct from full rapid scan (e.g., \cite{Mitchell2013}) in that our experiments still employ a small field modulation (\qty{4}{\micro\tesla}) and the field sweep rates (\qty{\approx2}{\milli\tesla\per\second}) are lower than those typically employed in rapid scan. The spectrum is recorded at \qty{90}{\degree} modulation phase, and typically records pseudo-zeroth-derivative (rather than the standard first-derivative for field-modulated EPR) lineshapes. This regime is particularly useful for quantifying low concentrations of long-lifetime defects \cite{Breeze2017}, and also for spectral analysis of defects which cannot be unsaturated by a standard \qty{60}{dB} pulse bridge at low temperature. 

The laser illumination was provided by an Omicron LuxX+ diode laser (LuxX+ 405-300) at \qty{405}{\nano\meter}, with a maximum power of \qty{300}{\milli\watt}. The laser was launched into an optical fiber (Thorlabs FT1000EMT) and the sample was mounted to the other end of the fiber inside the cryostat. This allows rotation of the sample in a single plane (perpendicular to the static field $B_0$) without the illumination variation inherent in launching light through the optical access window at the front of the cryostat. For pulsed measurements, the laser diode was directly modulated (rise times on the order of 2~nanoseconds) by the spectrometer.

\section{Experimental results}

\subsection{Laser build-up and orbital decay}
\begin{figure}
    \centering
    \includegraphics[width=0.5\linewidth]{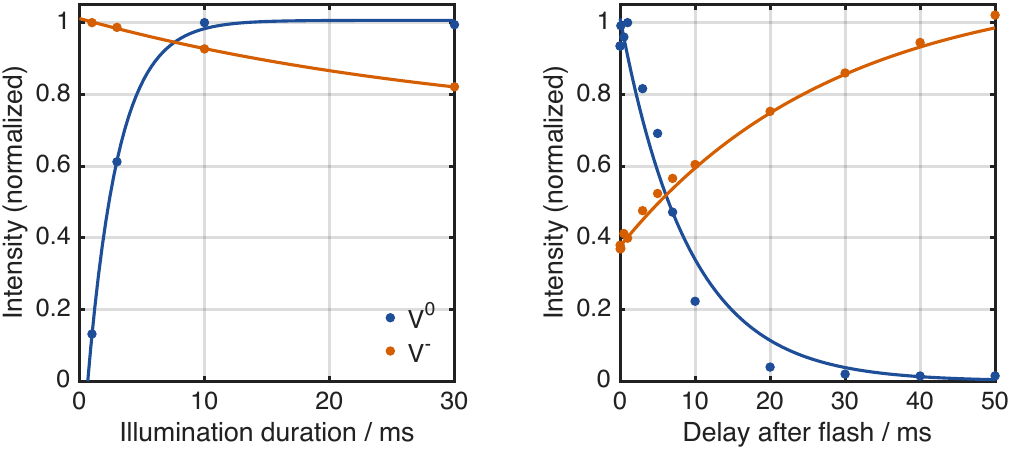}
    \caption{Echo-detected illumination behavior of \vneutral and \vminus at a laser power of \qty{300}{\milli\watt} and sample temperature of \qty{25}{\kelvin}. Pulse sequence for measurement given in Fig.~\ref{fig:nutations_and_pulse_sequence}a). a) System intensities as a function of illumination time. b) System intensities after the laser has switched off.}
    \label{fig:S_laser_build_up_and_decay}
\end{figure}

At a sample temperature of \qty{25}{\kelvin}, echo-detected intensities of \vneutral and \vminus as a function of laser illumination time give exponential time constants of \num{2.5} and \qty{32}{\milli\second} for the growth and decay of the two systems, respectively [Fig.~\ref{fig:S_laser_build_up_and_decay}]. Similarly, exponential fits to the system intensities after laser switch-off give decay / growth time constants of $\num{9.2}$ and \qty{28}{\milli\second}, respectively. The decay of \vneutral is almost identical to that measured by Van Wyk et al.~\cite{VanWyk1995} at \qty{5}{\kelvin}: it is currently unclear whether this is the intrinsic spin lifetime, or the orbital lifetime, as the intensity of the thermally-populated spin state may be undetectable in these measurements.

\subsection{Evidence for excess population in $\mathbf{T_2}$ or $\mathbf{E}$, and the sign of $\mathbf{a}$}
\label{subsec:S_a_E_T2_populations}
The extreme cases of $f$ (i.e., excess population in $T_2$ or $E$) and the sign of $a$ can be distinguished as follows:
\begin{enumerate}
    \itemsep0em 
    \item The phase of the central \ce{^{12}C} relative to the NN hyperfines is set by $sgn(a\cdot A_{\text{iso},NN})$.
    \item Given the high proportion of unpaired electron spin density on the nearest and next-nearest neighbor \cthir in both \vneutral and \vminus \cite{VanWyk1995,Isoya1992}, we take $A_{\text{iso},NN}>0$, so the relative phase is set by the sign of $a$.
    \item The phase of the central \ce{^{12}C} transition relative to a thermal spin (\vminus) is set by $(2-5f)a$. For $a>0$ and $f<2/5$ ($T_2$ excess), a sweep from low- to high-field therefore records absorption then emission; for $f>2/5$ ($E$ excess), a field sweep will record emission then absorption. 
\end{enumerate}

\begin{figure}[tbhp]
    \centering
    \includegraphics[width=0.8\linewidth]{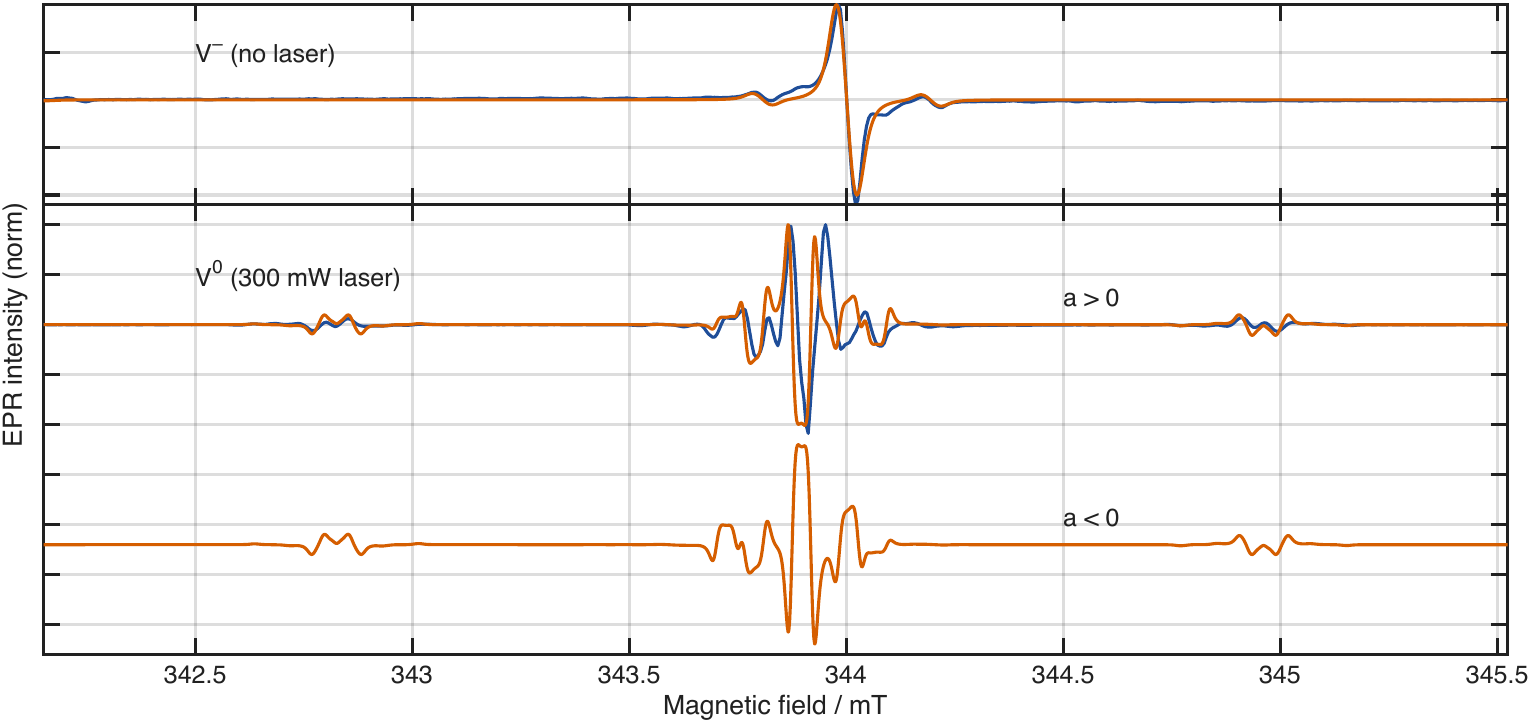}
    \caption{Comparison of experimental (blue) and simulated (orange) spectra collected with no laser illumination (upper) and with \qty{300}{\milli\watt} at \qty{405}{\nano\meter} (lower). The sample was at room temperature. Spectra were collected consecutively in identical experimental conditions (except for laser illumination). Simulations generated using easyspin \cite{Stoll2006} in standard slow passage field-modulated conditions, with identical simulation parameters. The \VAII simulation was generated using $a=\qty{16}{\kilo\hertz}$ and with $f=0$ i.e., with all population in the $T_2$ manifold. The effect of flipping the sign of $a$ is to swap the phase of the central line compared to the hyperfines (bottom). Setting $f=1$ (all population into the $E$ manifold) would invert the lower two simulations.}
    \label{fig:S_slow_passage_a_and_T2_comparison}
\end{figure}

The only effect of the population excess $f$ being in the $T_2$ or $E$ substates is to swap the sign of all transitions, effectively mirroring the spectrum about the x axis: we therefore need to determine the overall phase of the spectrum. Slow passage measurements at room temperature [Fig.~\ref{fig:S_slow_passage_a_and_T2_comparison}] give a concrete reference for the absorption phase of a thermally-populated spin (\vminus, no laser illumination). A second slow passage measurement taken under identical experimental conditions except with $\qty{300}{\milli\watt}$ of illumination at \qty{405}{\nano\meter} records the relative phase of \VAII. A corresponding simulation with $f=0$ (i.e., all population in the $T_2$ manifold) matches the experimental phase. A second simulation with an identical magnitude $a$ but flipped sign shows the effect is to flip the phase of the central (\ce{^12}C) transitions relative to the NN hyperfines: the phase of the hyperfine transitions is sensitive to $\mathrm{sign(a\cdot A_{NN})}$. 

We therefore conclude that $f<2/5$ ($T_2$ excess) and $a>0$.

\subsection{Newly-identified hyperfine transitions}
\begin{figure}
    \centering
    \includegraphics[width=0.3\linewidth]{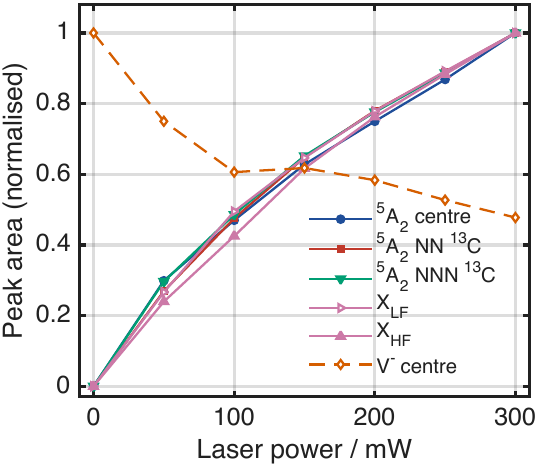}
    \caption{Laser power dependence of intensity of spectral features related to \VAII. An indicative intensity of $\vminus$ is given; however, as it overlaps with another feature which appears under laser illumination its intensity is difficult to evaluate at higher laser powers.}
    \label{fig:S_spectral_power_dependence}
\end{figure}

Two features, labeled $X$ in Fig.~\ref{fig:spectra_and_energy_levels}a), were found to scale with laser power identically to previously-identified features of \VAII [Fig.~\ref{fig:S_spectral_power_dependence}]. These transitions are also spin polarized, but with an opposite phase to the NN and NNN hyperfines. The phase of each transition is sensitive to $\mathrm{sign(a\cdot A_{\text{iso}})}$, where $A_{\text{iso}}$ is the isotropic value of the hyperfine coupling under consideration.  For \cthir, which has a positive gyromagnetic ratio, we expect $A_\text{iso}>0$ for hyperfine interactions in which there is non-zero unpaired electron spin density at the appropriate nucleus. Values of $A_\text{iso}<0$ are a result of core spin polarization for nuclei with negative unpaired electron spin density \cite{Abragam1986}. Given the high proportion of unpaired electron spin density on the nearest and next-nearest neighbor \cthir in both \vneutral and \vminus \cite{VanWyk1995,Isoya1992}, our $A_\text{iso}<0$ result for the newly-identified hyperfine transitions is consistent with the corresponding nuclei being more distant from the defect core. 

The simulations in the main text were produced with $A_\perp=\qty{-4.83}{\mega\hertz}$ and $A_\|=\qty{-7.83}{\mega\hertz}$, and with the primary axis along \hkl<111>. However, due to the proximity of these transitions to the central lines we were not able to produce a full roadmap and these values should be treated as a phenomenological fit to the \hkl<100> spectrum rather than a full set of accurate parameters.

\subsection{Spin system simulations}
\label{subsec:S_spin_system_simulations}
All spectral simulations were performed using easyspin \cite{Stoll2006}. To set the populations of the system, the full density matrix was constructed using (\ref{eqn:S_density_matrix_construction}) and assigned to the \verb|initState| field of the spin system. Slow passage simulations [Fig.~\ref{fig:S_slow_passage_a_and_T2_comparison}] were constructed as normal. 

The rapid-passage spectra were recorded under saturating microwave power with $\omega_{m}T_1 \gg 1$, and the demodulation was set to \qty{90}{\degree} phase relative to the field-modulation. For thermally polarized spins, the standard rapid passage signal follows the undifferentiated absorption lineshape \cite{Portis1955,Weger1960}. Since the \VAII has absorption and emission lines in very close proximity, its zeroth-harmonic spectrum looks approximately like a first-derivative lineshape: this is the reason the first-harmonic slow passage spectrum looks like a standard second-derivative spectrum [Fig.~\ref{fig:S_slow_passage_a_and_T2_comparison}]. 

\begin{figure}
    \centering
    \includegraphics[width=0.5\linewidth]{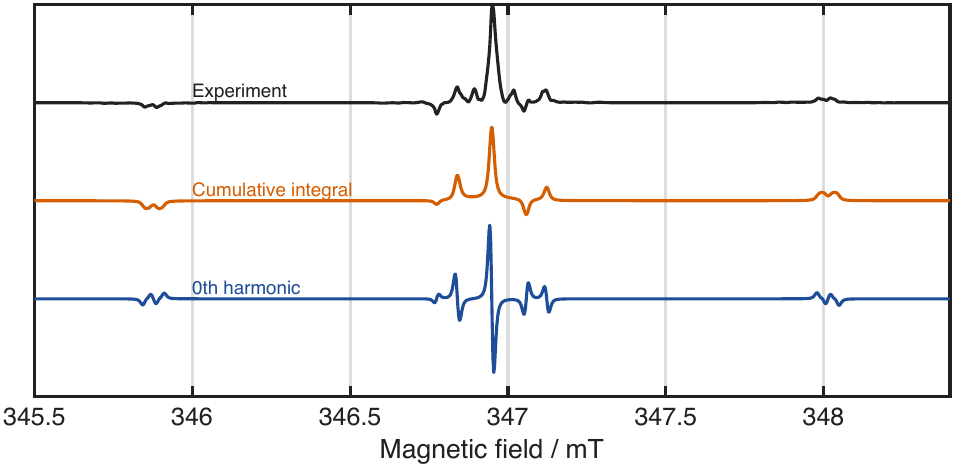}
    \caption{Comparison of experiment with rapid passage simulations. The zeroth-harmonic spectrum (bottom) is produced directly by easyspin. The central spectrum is produced by plotting the running integral of the lower spectrum: see text for details.}
    \label{fig:S_rapid_passage_simulation_examples}
\end{figure}

In our rapid-passage spectra [Figs.~\ref{fig:spectra_and_energy_levels}, \ref{fig:anisotropy_plots}], we find that instead of a pseudo-first-derivative spectrum,  we record a spectrum which is straightforwardly approximated by the cumulative integral [Fig.~{\ref{fig:S_rapid_passage_simulation_examples}}]. Time-dependent density-matrix simulation of the central \ce{^{12}C} cluster indicate that under our experimental conditions ($Q>3000$, source attenuation of $\qty{31}{dB}$ --- corresponding to $\omega_{B_1}/2\pi\approx\qty{150}{\kilo\hertz}$), the system response is proportional to the first moment of a given spin packet group, resulting in a pseudo-integrated response. A cumulative integral using standard spectral (easyspin \verb|pepper|) simulations was therefore employed to approximate the rapid passage spectra. 

The lineshape approximation does not impact any of our conclusions. The phase of the simulation is kept constant over the rotation sweeps in Fig.~\ref{fig:anisotropy_plots} and therefore the phenomenological lineshapes do not affect the interpretation of the anisotropic behavior. The overall phase of the spectrum (and hence the determination of excess population in $E$ or $T_2$ is purely based on a slow passage spectrum [Fig.~\ref{fig:S_slow_passage_a_and_T2_comparison}] and is therefore independent of the rapid passage lineshape discussion. 

Numerical simulations of the nutation and echo decay experiments (using the \verb|spidyan| function of easyspin) were used to check the analytical expressions given in \S\ref{sec:S_the_model}.

\section{Sample details}
\label{sec:S_sample_details}
The only reported observation of the \VAII state of the \vneutral in the literature was in the study of a type~IaB diamond which contained a significant \qty{800}{\ppm} of nitrogen in the form \ce{N_4V^0} \cite{VanWyk1995}. Following irradiation by \qty{2}{\mega\electronvolt} electrons, the sample additionally contained \num{0.4} and \qty{0.14}{\ppm} of \nsneutral and \vminus, respectively. In the work by Van Wyk et al., it was postulated that the creation of the \vneutral \VAII state was via the photoionization of \vminus. 

In the course of this work we have studied the \VAII state in several samples and find that its production is less sample-sensitive than the paucity of literature might suggest. Specifically, we have produced the \VAII state in CVD-grown (Element Six Ltd., UK) type IIa (high-purity, $[\nsneutral]<\qty{20}{\ppb}$, boron undetectable by FTIR; Sample~A) and type IIb (boron-doped $[\bsneutral]\approx\qty{0.8}{\ppm}$; undetectable substitutional nitrogen by EPR; Sample~B) samples: the samples were both irradiated with \qty{2}{\mega\electronvolt} electrons to a dose of \qty{5e17}{e^-.cm^{-2}} (Takasaki Institute for Advanced Quantum Science, Japan). Following irradiation, there was no detectable \vminus in either sample by UV-Vis absorption measurements (via the ND1 optical transition at \qty{395}{\nano\meter} \cite{davies1999}). The presence of \vminus in the EPR spectra is an artefact of prior photoexcitation; however, its presence was useful in the verification of the nutation behavior and analysis of the relative phase to set the value of $a,f$. 

All measurements reported in this manuscript were performed using Sample~A. 

\bibliography{library}

@article{Mindarava2026,
archivePrefix = {arXiv},
arxivId = {2612.27013},
author = {Mindarava, Yuliya and Korzeczek, Martin C. and Kazak, Lev and Onoda, Shinobu and Knolle, Wolfgang and Tsuji, Hirokazu and Kobayashi, Yutaka and Isoya, Junichi and Blinder, R{\'{e}}mi and Plenio, Martin B. and Jelezko, Fedor},
eprint = {2612.27013},
journal = {arXiv:2612.27013},
month = {dec},
title = {{A Low-Anisotropy Optically Polarizable Vacancy Defect in Diamond for Nuclear Hyperpolarization}},
url = {https://arxiv.org/pdf/2612.27013},
year = {2026}
}

@article{Stoll2006,
author = {Stoll, Stefan and Schweiger, Arthur},
doi = {10.1016/j.jmr.2005.08.013},
issn = {1090-7807},
journal = {J. Magn. Reson.},
month = {jan},
number = {1},
pages = {42--55},
pmid = {16188474},
title = {{EasySpin, a comprehensive software package for spectral simulation and analysis in EPR.}},
url = {http://dx.doi.org/10.1016/j.jmr.2005.08.013},
volume = {178},
year = {2006}
}

@article{Acosta2008,
archivePrefix = {arXiv},
arxivId = {0709.4283},
author = {Acosta, V M and Auzinsh, M and Gawlik, W and Grisins, P and Higbie, J M and Kimball, D. F. Jackson and Krzemien, L and Ledbetter, M P and Pustelny, S and Rochester, S M and Yashchuk, V V and Budker, D},
doi = {10.1364/oe.16.011423},
eprint = {0709.4283},
issn = {10944087},
journal = {Opt. Express},
month = {jul},
number = {15},
pages = {11423},
pmid = {18648462},
publisher = {Optica Publishing Group},
title = {{Production and detection of atomic hexadecapole at Earth's magnetic field}},
url = {https://opg.optica.org/viewmedia.cfm?uri=oe-16-15-11423{\&}seq=0{\&}html=true https://opg.optica.org/abstract.cfm?uri=oe-16-15-11423 https://opg.optica.org/oe/abstract.cfm?uri=oe-16-15-11423},
volume = {16},
year = {2008}
}

@article{Gottscholl,
author = {Gottscholl, Andreas and Kianinia, Mehran and Soltamov, Victor and Orlinskii, Sergei and Mamin, Georgy and Bradac, Carlo and Kasper, Christian and Krambrock, Klaus and Sperlich, Andreas and Toth, Milos and Aharonovich, Igor and Dyakonov, Vladimir},
doi = {10.1038/s41563-020-0619-6},
issn = {14764660},
journal = {Nat. Mater.},
number = {5},
pages = {540--545},
pmid = {32094496},
title = {{Initialization and read-out of intrinsic spin defects in a van der Waals crystal at room temperature}},
url = {https://doi.org/10.1038/s41563-020-0619-6},
volume = {19},
year = {2020}
}

@article{Yu2025,
author = {Yu, Xi and Wilhelm, Benjamin and Holmes, Danielle and Vaartjes, Arjen and Schwienbacher, Daniel and Nurizzo, Martin and Kringh{\o}j, Anders and Blankenstein, Mark R.van and Jakob, Alexander M. and Gupta, Pragati and Hudson, Fay E. and Itoh, Kohei M. and Murray, Riley J. and Blume-Kohout, Robin and Ladd, Thaddeus D. and Anand, Namit and Dzurak, Andrew S. and Sanders, Barry C. and Jamieson, David N. and Morello, Andrea},
doi = {10.1038/s41567-024-02745-0},
issn = {17452481},
journal = {Nat. Phys.},
month = {jan},
number = {3},
pages = {362--367},
publisher = {Nature Publishing Group},
title = {{Schr{\"{o}}dinger cat states of a nuclear spin qudit in silicon}},
url = {https://www.nature.com/articles/s41567-024-02745-0},
volume = {21},
year = {2025}
}

@article{Soltamov2012,
author = {Soltamov, Victor A. and Soltamova, Alexandra A. and Baranov, Pavel G. and Proskuryakov, Ivan I.},
doi = {10.1103/PhysRevLett.108.226402},
issn = {00319007},
journal = {Phys. Rev. Lett.},
month = {may},
number = {22},
pages = {226402},
publisher = {American Physical Society},
title = {{Room temperature coherent spin alignment of silicon vacancies in 4H- and 6H-SiC}},
url = {https://journals.aps.org/prl/abstract/10.1103/PhysRevLett.108.226402},
volume = {108},
year = {2012}
}

@article{Rose2018,
author = {Rose, Brendon C and Huang, Ding and Zhang, Zi-Huai and Stevenson, Paul and Tyryshkin, Alexei M and Sangtawesin, Sorawis and Srinivasan, Srikanth and Loudin, Lorne and Markham, Matthew L and Edmonds, Andrew M and Twitchen, Daniel J and Lyon, Stephen A and de Leon, Nathalie P.},
doi = {10.1126/science.aao0290},
issn = {0036-8075},
journal = {Science},
month = {jul},
number = {6397},
pages = {60--63},
title = {{Observation of an environmentally insensitive solid-state spin defect in diamond}},
url = {http://www.sciencemag.org/lookup/doi/10.1126/science.aao0290},
volume = {361},
year = {2018}
}

@article{Widmann2015,
author = {Widmann, Matthias and Lee, Sang Yun and Rendler, Torsten and Son, Nguyen Tien and Fedder, Helmut and Paik, Seoyoung and Yang, Li Ping and Zhao, Nan and Yang, Sen and Booker, Ian and Denisenko, Andrej and Jamali, Mohammad and {Ali Momenzadeh}, S. and Gerhardt, Ilja and Ohshima, Takeshi and Gali, Adam and Janz{\'{e}}n, Erik and Wrachtrup, J{\"{o}}rg},
doi = {10.1038/nmat4145},
issn = {14764660},
journal = {Nat. Mater.},
month = {feb},
number = {2},
pages = {164--168},
publisher = {Nature Publishing Group},
title = {{Coherent control of single spins in silicon carbide at room temperature}},
url = {http://www.nature.com/articles/nmat4145},
volume = {14},
year = {2015}
}

@phdthesis{Cann2009,
author = {Cann, B L},
school = {University of Warwick},
title = {{Magnetic resonance studies of point defects in diamond}},
url = {http://wrap.warwick.ac.uk/3125/},
year = {2009}
}

@article{Astashkin1990,
author = {Astashkin, A. V. and Schweiger, A.},
doi = {10.1016/0009-2614(90)85493-V},
issn = {00092614},
journal = {Chem. Phys. Lett.},
month = {nov},
number = {6},
pages = {595--602},
publisher = {North-Holland},
title = {{Electron-spin transient nutation: a new approach to simplify the interpretation of ESR spectra}},
url = {https://www.sciencedirect.com/science/article/pii/000926149085493V},
volume = {174},
year = {1990}
}

@article{Riedel2012,
archivePrefix = {arXiv},
arxivId = {1210.0505},
author = {Riedel, D. and Fuchs, F. and Kraus, H. and V{\"{a}}th, S. and Sperlich, A. and Dyakonov, V. and Soltamova, A. A. and Baranov, P. G. and Ilyin, V. A. and Astakhov, G. V.},
doi = {10.1103/PhysRevLett.109.226402},
eprint = {1210.0505},
issn = {00319007},
journal = {Phys. Rev. Lett.},
month = {nov},
number = {22},
pages = {226402},
publisher = {American Physical Society},
title = {{Resonant addressing and manipulation of silicon vacancy qubits in silicon carbide}},
url = {https://journals.aps.org/prl/abstract/10.1103/PhysRevLett.109.226402},
volume = {109},
year = {2012}
}

@article{FernandezdeFuentes2024,
archivePrefix = {arXiv},
arxivId = {2306.07453},
author = {{Fern{\'{a}}ndez de Fuentes}, Irene and Botzem, Tim and Johnson, Mark A.I. and Vaartjes, Arjen and Asaad, Serwan and Mourik, Vincent and Hudson, Fay E. and Itoh, Kohei M. and Johnson, Brett C. and Jakob, Alexander M. and McCallum, Jeffrey C. and Jamieson, David N. and Dzurak, Andrew S. and Morello, Andrea},
doi = {10.1038/s41467-024-45368-y},
eprint = {2306.07453},
issn = {20411723},
journal = {Nat. Commun.},
month = {dec},
number = {1},
pages = {1380},
pmid = {38355747},
publisher = {Nature Research},
title = {{Navigating the 16-dimensional Hilbert space of a high-spin donor qudit with electric and magnetic fields}},
url = {https://pmc.ncbi.nlm.nih.gov/articles/PMC11258329/},
volume = {15},
year = {2024}
}

@article{Mitchell2013,
author = {Mitchell, Deborah G. and Tseitlin, Mark and Quine, Richard W. and Meyer, Virginia and Newton, Mark E. and Schnegg, Alexander and George, Benjamin and Eaton, Sandra S. and Eaton, Gareth R.},
doi = {10.1080/00268976.2013.792959},
isbn = {0026-8976},
issn = {00268976},
journal = {Mol. Phys.},
month = {oct},
number = {18-19},
pages = {2664--2673},
publisher = {Taylor {\&} Francis},
title = {{X-band rapid-scan EPR of samples with long electron spin relaxation times: A comparison of continuous wave, pulse and rapid-scan EPR}},
url = {http://www.tandfonline.com/doi/abs/10.1080/00268976.2013.792959},
volume = {111},
year = {2013}
}

@book{Dresselhaus2008,
address = {Berlin, Heidelberg},
author = {Dresselhaus, Mildred S. and Dresselhaus, Gene and Jorio, Ado},
doi = {10.1007/978-3-540-32899-5},
isbn = {978-3-540-32897-1},
issn = {00160032},
month = {apr},
number = {4},
publisher = {Springer Berlin Heidelberg},
title = {{Group Theory}},
url = {https://linkinghub.elsevier.com/retrieve/pii/S0016003262911389 http://link.springer.com/10.1007/978-3-540-32899-5},
volume = {273},
year = {2008}
}

@article{Weger1960,
author = {Weger, M.},
doi = {10.1002/J.1538-7305.1960.TB03951.X},
issn = {1538-7305},
journal = {Bell Syst. Tech. J.},
month = {jul},
number = {4},
pages = {1013--1112},
publisher = {John Wiley {\&} Sons, Ltd},
title = {{Passage Effects in Paramagnetic Resonance Experiments}},
url = {/doi/pdf/10.1002/j.1538-7305.1960.tb03951.x https://onlinelibrary.wiley.com/doi/abs/10.1002/j.1538-7305.1960.tb03951.x https://onlinelibrary.wiley.com/doi/10.1002/j.1538-7305.1960.tb03951.x},
volume = {39},
year = {1960}
}

@article{Soltamov2019,
author = {Soltamov, V. A. and Kasper, C. and Poshakinskiy, A. V. and Anisimov, A. N. and Mokhov, E. N. and Sperlich, A. and Tarasenko, S. A. and Baranov, P. G. and Astakhov, G. V. and Dyakonov, V.},
doi = {10.1038/s41467-019-09429-x},
isbn = {4146701909429x},
issn = {20411723},
journal = {Nat. Commun.},
month = {apr},
number = {1},
pages = {1678--},
pmid = {30975985},
publisher = {Nature Publishing Group},
title = {{Excitation and coherent control of spin qudit modes in silicon carbide at room temperature}},
url = {https://www.nature.com/articles/s41467-019-09429-x},
volume = {10},
year = {2019}
}

@article{Bhaskar2020,
archivePrefix = {arXiv},
arxivId = {1909.01323},
author = {Bhaskar, M. K. and Riedinger, R. and Machielse, B. and Levonian, D. S. and Nguyen, C. T. and Knall, E. N. and Park, H. and Englund, D. and Lon{\v{c}}ar, M. and Sukachev, D. D. and Lukin, M. D.},
doi = {10.1038/s41586-020-2103-5},
eprint = {1909.01323},
issn = {14764687},
journal = {Nature},
number = {7801},
pages = {60--64},
pmid = {32238931},
publisher = {Springer US},
title = {{Experimental demonstration of memory-enhanced quantum communication}},
url = {http://dx.doi.org/10.1038/s41586-020-2103-5},
volume = {580},
year = {2020}
}

@article{Jelezko2004,
author = {Jelezko, F. and Gaebel, T. and Popa, I. and Gruber, A. and Wrachtrup, J.},
doi = {10.1103/PhysRevLett.92.076401},
issn = {10797114},
journal = {Phys. Rev. Lett.},
month = {feb},
number = {7},
pages = {076401},
publisher = {American Physical Society},
title = {{Observation of Coherent Oscillations in a Single Electron Spin}},
url = {https://journals.aps.org/prl/abstract/10.1103/PhysRevLett.92.076401},
volume = {92},
year = {2004}
}

@article{Bayliss2020,
archivePrefix = {arXiv},
arxivId = {2004.07998},
author = {Bayliss, S. L. and Laorenza, D. W. and Mintun, P. J. and Kovos, B. D. and Freedman, D. E. and Awschalom, D. D.},
doi = {10.1126/science.abb9352},
eprint = {2004.07998},
issn = {10959203},
journal = {Science},
month = {dec},
number = {6522},
pages = {1309--1312},
pmid = {33184235},
publisher = {Science},
title = {{Optically addressable molecular spins for quantum information processing}},
url = {https://pubmed.ncbi.nlm.nih.gov/33184235/},
volume = {370},
year = {2020}
}

@article{DeRaedt2012,
archivePrefix = {arXiv},
arxivId = {1112.2667},
author = {{De Raedt}, Hans and Barbara, Bernard and Miyashita, Seiji and Michielsen, Kristel and Bertaina, Sylvain and Gambarelli, Serge},
doi = {10.1103/PhysRevB.85.014408},
eprint = {1112.2667},
issn = {10980121},
journal = {Phys. Rev. B},
month = {jan},
number = {1},
pages = {014408},
publisher = {American Physical Society},
title = {{Quantum simulations and experiments on Rabi oscillations of spin qubits: Intrinsic vs extrinsic damping}},
url = {https://journals.aps.org/prb/abstract/10.1103/PhysRevB.85.014408},
volume = {85},
year = {2012}
}

@article{Torrey1949,
author = {Torrey, H. C.},
doi = {10.1103/PhysRev.76.1059},
issn = {0031899X},
journal = {Phys. Rev.},
month = {oct},
number = {8},
pages = {1059},
publisher = {American Physical Society},
title = {{Transient Nutations in Nuclear Magnetic Resonance}},
url = {https://journals.aps.org/pr/abstract/10.1103/PhysRev.76.1059},
volume = {76},
year = {1949}
}

@article{Doherty2013,
author = {Doherty, Marcus W. and Manson, Neil B. and Delaney, Paul and Jelezko, Fedor and Wrachtrup, J{\"{o}}rg and Hollenberg, Lloyd C.L. L},
doi = {10.1016/j.physrep.2013.02.001},
isbn = {0370-1573},
issn = {03701573},
journal = {Phys. Rep.},
month = {jul},
number = {1},
pages = {1--45},
publisher = {Elsevier B.V.},
title = {{The nitrogen-vacancy colour centre in diamond}},
url = {http://www.sciencedirect.com/science/article/pii/S0370157313000562 http://dx.doi.org/10.1016/j.physrep.2013.02.001},
volume = {528},
year = {2013}
}

@article{Chai2024,
author = {Chai, Yanchao and Jiang, Liwei and Liu, Jiali and Zhao, Xin and Tian, Mengnan and Lu, Zhenglong and Lei, Xusheng and Wang, Zhuo and Quan, Wei},
doi = {10.1002/qute.202400063},
issn = {25119044},
journal = {Adv. Quantum Technol.},
month = {aug},
number = {8},
pages = {2400063},
publisher = {John Wiley and Sons Inc},
title = {{Identification and Manipulation of Atomic Polarization Moments for Nonlinear Magneto-Optical Rotation Atomic Magnetometers}},
url = {/doi/pdf/10.1002/qute.202400063 https://onlinelibrary.wiley.com/doi/abs/10.1002/qute.202400063 https://advanced.onlinelibrary.wiley.com/doi/10.1002/qute.202400063},
volume = {7},
year = {2024}
}

@phdthesis{Breeze2017,
author = {Breeze, Ben G.},
school = {University of Warwick},
title = {{Electron paramagnetic resonance studies of point defects in diamond: quantification, spin polarisation and preferential orientation}},
year = {2017}
}

@article{Yashchuk2003,
archivePrefix = {arXiv},
arxivId = {physics/0302079},
author = {Yashchuk, V. V. and Budker, D. and Gawlik, W. and Kimball, D. F. and Malakyan, Yu P. and Rochester, S. M.},
doi = {10.1103/PhysRevLett.90.253001},
eprint = {0302079},
issn = {10797114},
journal = {Phys. Rev. Lett.},
month = {jun},
number = {25},
pages = {253001},
primaryClass = {physics},
publisher = {American Physical Society},
title = {{Selective Addressing of High-Rank Atomic Polarization Moments}},
url = {https://journals.aps.org/prl/abstract/10.1103/PhysRevLett.90.253001},
volume = {90},
year = {2003}
}

@article{Portis1955,
author = {Portis, A. M.},
doi = {10.1103/PhysRev.100.1219},
issn = {0031899X},
journal = {Phys. Rev.},
month = {nov},
number = {4},
pages = {1219},
publisher = {American Physical Society},
title = {{Rapid Passage Effects in Electron Spin Resonance}},
url = {https://journals.aps.org/pr/abstract/10.1103/PhysRev.100.1219},
volume = {100},
year = {1955}
}

@article{Adambukulam2024,
archivePrefix = {arXiv},
arxivId = {2309.04126},
author = {Adambukulam, C. and Johnson, B. C. and Morello, A. and Laucht, A.},
doi = {10.1103/PhysRevLett.132.060603},
eprint = {2309.04126},
issn = {10797114},
journal = {Phys. Rev. Lett.},
month = {feb},
number = {6},
pages = {060603},
pmid = {38394595},
publisher = {American Physical Society},
title = {{Hyperfine Spectroscopy and Fast, All-Optical Arbitrary State Initialization and Readout of a Single, Ten-Level Ge 73 Vacancy Nuclear Spin Qudit in Diamond}},
url = {https://journals.aps.org/prl/abstract/10.1103/PhysRevLett.132.060603},
volume = {132},
year = {2024}
}

@article{Fang2013,
archivePrefix = {arXiv},
arxivId = {1212.1495},
author = {Fang, Kejie and Acosta, Victor M. and Santori, Charles and Huang, Zhihong and Itoh, Kohei M. and Watanabe, Hideyuki and Shikata, Shinichi and Beausoleil, Raymond G.},
doi = {10.1103/PhysRevLett.110.130802},
eprint = {1212.1495},
isbn = {0031-9007 1079-7114},
issn = {00319007},
journal = {Phys. Rev. Lett.},
number = {13},
pages = {130802},
pmid = {23581305},
title = {{High-sensitivity magnetometry based on quantum beats in diamond nitrogen-vacancy centers}},
volume = {110},
year = {2013}
}

@article{Mamin2014,
archivePrefix = {arXiv},
arxivId = {1404.7480},
author = {Mamin, H. J. and Sherwood, M. H. and Kim, M. and Rettner, C. T. and Ohno, K. and Awschalom, D. D. and Rugar, D.},
doi = {10.1103/PhysRevLett.113.030803},
eprint = {1404.7480},
issn = {10797114},
journal = {Phys. Rev. Lett.},
number = {3},
pages = {030803},
pmid = {25083629},
title = {{Multipulse double-quantum magnetometry with near-surface nitrogen-vacancy centers}},
volume = {113},
year = {2014}
}

@article{Isoya1992,
author = {Isoya, J. and Kanda, H. and Uchida, Y. and Lawson, S. and Yamasaki, S. and Itoh, H. and Morita, Y.},
doi = {10.1103/PhysRevB.45.1436},
issn = {0163-1829},
journal = {Phys. Rev. B},
month = {jan},
number = {3},
pages = {1436--1439},
title = {{EPR identification of the negatively charged vacancy in diamond}},
url = {http://0-prb.aps.org.pugwash.lib.warwick.ac.uk/abstract/PRB/v45/i3/p1436{\_}1},
volume = {45},
year = {1992}
}

@article{Travesedo2026,
author = {Travesedo, J. and Huang, Z. W. and Mykolyshyn, L. and Thill, N. and Pallegoix, L. and Goldner, P. and Chaneliere, T. and Bertaina, S. and Charpentier, T. and Esteve, D. and Abgrall, P. and Vion, D. and OSullivan, J. and Flurin, E. and Bertet, P.},
journal = {arXiv:2605.02857},
month = {may},
title = {{Precision hyperfine spectroscopy of an individual nuclear-spin-9/2}},
url = {http://arxiv.org/abs/2605.02857},
year = {2026}
}

@article{Wolfowicz2021,
author = {Wolfowicz, Gary and Heremans, F. Joseph and Anderson, Christopher P. and Kanai, Shun and Seo, Hosung and Gali, Adam and Galli, Giulia and Awschalom, David D.},
doi = {10.1038/s41578-021-00306-y},
issn = {20588437},
journal = {Nat. Rev. Mater.},
month = {apr},
number = {10},
pages = {906--925},
publisher = {Nature Publishing Group},
title = {{Quantum guidelines for solid-state spin defects}},
url = {https://www.nature.com/articles/s41578-021-00306-y},
volume = {6},
year = {2021}
}

@book{Abragam1986,
address = {New York},
author = {Abragam, A. and Bleaney, B.},
edition = {2},
publisher = {Dover Publications, Inc.},
title = {{Electron Paramagnetic Resonance of Transition Ions}},
year = {1986}
}

@article{Hesselmeier2024,
author = {Hesselmeier, Erik and Kuna, Pierre and Tak{\'{a}}cs, Istv{\'{a}}n and Iv{\'{a}}dy, Viktor and Knolle, Wolfgang and Son, Nguyen Tien and Ghezellou, Misagh and Ul-Hassan, Jawad and Dasari, Durga and Kaiser, Florian and Vorobyov, Vadim and Wrachtrup, J{\"{o}}rg},
doi = {10.1103/PhysRevLett.132.090601},
issn = {10797114},
journal = {Phys. Rev. Lett.},
month = {feb},
number = {9},
pages = {090601},
pmid = {38489642},
publisher = {American Physical Society},
title = {{Qudit-Based Spectroscopy for Measurement and Control of Nuclear-Spin Qubits in Silicon Carbide}},
url = {https://journals.aps.org/prl/abstract/10.1103/PhysRevLett.132.090601},
volume = {132},
year = {2024}
}

@article{Budker2002,
author = {Budker, D. and Gawlik, W. and Kimball, D. F. and Rochester, S. M. and Yashchuk, V. V. and Weis, A.},
doi = {10.1103/RevModPhys.74.1153},
issn = {00346861},
journal = {Rev. Mod. Phys.},
month = {nov},
number = {4},
pages = {1153--1201},
publisher = {American Physical Society},
title = {{Resonant nonlinear magneto-optical effects in atoms}},
url = {https://journals.aps.org/rmp/abstract/10.1103/RevModPhys.74.1153},
volume = {74},
year = {2002}
}

@article{Green2017c,
archivePrefix = {arXiv},
arxivId = {1705.10205},
author = {Green, B. L. and Mottishaw, S. and Breeze, B. G. and Edmonds, A. M. and D'Haenens-Johansson, U. F.S. and Doherty, M. W. and Williams, S. D. and Twitchen, D. J. and Newton, M. E.},
doi = {10.1103/PhysRevLett.119.096402},
eprint = {1705.10205},
issn = {10797114},
journal = {Phys. Rev. Lett.},
month = {aug},
number = {9},
pages = {096402},
pmid = {28949565},
title = {{Neutral Silicon-Vacancy Center in Diamond: Spin Polarization and Lifetimes}},
url = {http://arxiv.org/abs/1705.10205 https://link.aps.org/doi/10.1103/PhysRevLett.119.096402},
volume = {119},
year = {2017}
}

@article{Davies1999,
author = {Davies, Gordon},
issn = {0921-4526},
journal = {Phys. B Condens. Matter},
month = {dec},
pages = {15--23},
title = {{Current problems in diamond: towards a quantitative understanding}},
url = {http://www.sciencedirect.com/science/article/B6TVH-3YYVCK0-5Y/2/483f0c8b713a875e2ea3c55668a0996c},
volume = {273-274},
year = {1999}
}

@article{VanWyk1995,
author = {van Wyk, J. A. and Tucker, O. and Newton, M. and Baker, J. and Woods, G. and Spear, P.},
doi = {10.1103/PhysRevB.52.12657},
issn = {0163-1829},
journal = {Phys. Rev. B},
month = {nov},
number = {17},
pages = {12657--12667},
publisher = {American Physical Society},
shorttitle = {Phys. Rev. B},
title = {{Magnetic-resonance measurements on the 5A2 excited state of the neutral vacancy in diamond}},
url = {http://link.aps.org/doi/10.1103/PhysRevB.52.12657},
volume = {52},
year = {1995}
}

@article{Awschalom2018,
author = {Awschalom, David D. and Hanson, Ronald and Wrachtrup, J{\"{o}}rg and Zhou, Brian B.},
doi = {10.1038/s41566-018-0232-2},
issn = {17494893},
journal = {Nat. Photonics},
month = {sep},
number = {9},
pages = {516--527},
publisher = {Nature Publishing Group},
title = {{Quantum technologies with optically interfaced solid-state spins}},
url = {http://www.nature.com/articles/s41566-018-0232-2},
volume = {12},
year = {2018}
}

@article{Atature2018,
author = {Atat{\"{u}}re, Mete and Englund, Dirk and Vamivakas, Nick and Lee, Sang-Yun and Wrachtrup, Joerg},
doi = {10.1038/s41578-018-0008-9},
issn = {2058-8437},
journal = {Nat. Rev. Mater.},
month = {may},
number = {5},
pages = {38--51},
title = {{Material platforms for spin-based photonic quantum technologies}},
url = {http://www.nature.com/articles/s41578-018-0008-9 https://doi.org/10.1038/s41578-018-0008-9},
volume = {3},
year = {2018}
}

@article{Stoll1998,
author = {Stoll, S. and Jeschke, G. and Willer, M. and Schweiger, A.},
doi = {10.1006/jmre.1997.1285},
issn = {10907807},
journal = {J. Magn. Reson.},
month = {jan},
number = {1},
pages = {86--96},
pmid = {9469902},
publisher = {Academic Press},
title = {{Nutation-Frequency Correlated EPR Spectroscopy: The PEANUT Experiment}},
url = {https://www.sciencedirect.com/science/article/pii/S1090780797912854?via{\%}3Dihub},
volume = {130},
year = {1998}
}

@article{Bauch2018,
author = {Bauch, Erik and Hart, Connor A. and Schloss, Jennifer M. and Turner, Matthew J. and Barry, John F. and Kehayias, Pauli and Singh, Swati and Walsworth, Ronald L.},
doi = {10.1103/PhysRevX.8.031025},
issn = {21603308},
journal = {Phys. Rev. X},
month = {jul},
number = {3},
pages = {031025},
publisher = {American Physical Society},
title = {{Ultralong Dephasing Times in Solid-State Spin Ensembles via Quantum Control}},
url = {https://journals.aps.org/prx/abstract/10.1103/PhysRevX.8.031025},
volume = {8},
year = {2018}
}

\end{document}